\documentclass[aps,prl,reprint]{revtex4-2}
\usepackage{graphicx}

\begin{document}

\title{A transferable map from local structure to the Kohn–Sham potential}

\author{Liang Fu}

\affiliation{Department of Physics, Massachusetts
Institute of Technology, Cambridge, Massachusetts
02139, USA}

\begin{abstract}
By exploiting the local nature of chemical bonding, we 
learn a transferable map from structure to
the Kohn--Sham potential, using the electron densities
of small systems as training data. A neural network
determines each bond's contribution to the potential
from its local geometry. A single
diagonalization of the resulting Kohn--Sham Hamiltonian
then yields the electron density of the entire system.
We train this structure-to-potential (S2P) map on
small hydrocarbons and apply it to predict the electron
densities of larger ones, achieving lower mean error
than any of seven widely used density functionals. 
\end{abstract}

\maketitle
\clubpenalty=10000
\widowpenalty=10000

\emph{Introduction.---}%
Kohn–Sham density functional theory maps a system of interacting electrons onto an auxiliary system of noninteracting electrons with the same ground-state density \cite{Kohn1965}. The effects of electron interactions on the density enter through a single function of position, the Kohn–Sham potential. Once this potential is known, we solve a one-electron Schrödinger equation for the auxiliary system. Summing the densities of its occupied spin orbitals gives the ground-state density of the interacting system.

It is customary to express the Kohn–Sham potential as a sum of three contributions. The external potential is determined by the positions and charges of the nuclei, while the Hartree potential is the classical electrostatic potential generated by the electron density. The remaining contribution, the exchange–correlation potential, is a universal functional of the electron density. Its exact form is unknown and must be approximated in practice.

The widely used Perdew–Burke–Ernzerhof (PBE) functional approximates the exchange–correlation energy in terms of the electron density and its gradient \cite{Perdew1996}. It often provides a good description of electronic structure at relatively low computational cost. Nevertheless, systematic errors remain even for simple molecules. For example, in both LiH and H\(_2\)O, the PBE exchange–correlation potential exhibits a local minimum at the hydrogen nucleus along the bond axis, where the exact potential exhibits a local maximum \cite{Kanungo2021}.

One way to improve upon PBE is to incorporate additional information from the occupied Kohn–Sham orbitals. For example, meta-generalized gradient approximations such as SCAN and \(r^2\)SCAN also employ the kinetic energy density \cite{Sun2015,Furness2020}. Hybrid functionals such as PBE0~\cite{Adamo1999} and B3LYP~\cite{Becke1993,Stephens1994} incorporate a fraction of exact exchange. Both approaches can improve the accuracy of molecular electron densities \cite{Gubler2025}. However, the evaluation of the kinetic energy density in meta-GGAs and of nonlocal exchange in hybrid functionals can substantially increase the computational cost relative to PBE.

Recent development of machine learning has opened up new possibilities for density functional theory \cite{Tozer1996, Snyder2012, Brockherde2017}. Neural networks have been trained on accurate many-body calculations to learn the exchange–correlation energy functional \cite{Dick2020,Kanungo2025} or the exchange–correlation potential directly \cite{Zhou2019}. More recent work has also explored learning potentials directly from structural information ~\cite{Yuan2026, Chen2026}.

A central challenge in machine learning for density functional theory is transferability. Accurate many-body calculations become prohibitively expensive as the number of electrons increases. It is therefore highly desirable to learn from small systems and apply the knowledge gained to larger and more complex systems, while retaining the computational efficiency of conventional density functional theory.

In this work, we introduce a physics-informed approach
to learning how the Kohn--Sham potential depends on
\emph{local} structure. The Kohn–Sham potential occupies a special place in density functional theory. It determines the ground-state electron density and, conversely, is uniquely determined by that density up to an additive constant \cite{Hohenberg1964}. This observation suggests that one can learn the Kohn–Sham potential directly from accurate electron densities \emph{without} knowing the exact exchange–correlation energy functional. 

By exploiting the local nature of chemical bonding,
we learn a \emph{transferable} map from structure to the
Kohn--Sham potential using the electron densities of
small molecules as training data. We then apply this 
structure-to-potential (S2P) map to larger molecules without further training.
A single neural network learns how each bond's
contribution to the Kohn--Sham potential depends
on its \emph{local} geometry. In the present
implementation (PBE$+$S2P), we add these bond
contributions to the self-consistent PBE potential.

To demonstrate the accuracy and transferability of S2P,
we consider all 69 distinct neutral hydrocarbons in
GMTKN55 with up to six carbon atoms and a singlet
ground state~\cite{Goerigk2017}. We train on
coupled-cluster singles and doubles (CCSD) electron
densities of the 21 C$_1$--C$_4$ molecules and predict
those of the remaining 48 C$_5$--C$_6$ molecules. 
Remarkably, even the largest density error of PBE$+$S2P
on the test set is well below the smallest error of PBE.
At essentially the same computational cost as PBE,
we achieve a nearly threefold reduction in the mean
density error. Our mean error is even lower than that
of SCAN, the most accurate of the seven density
functionals considered here.

\emph{From local structure to the Kohn--Sham potential.---}%
For an isolated atom, it is natural to describe the
Kohn--Sham potential by a spherically symmetric function
centered on the nucleus. When two atoms form a chemical
bond, the electron density is redistributed both in
the vicinity of the nuclei and in the region between
them. This observation suggests introducing an additional
spherically symmetric potential centered at the midpoint
of the bond.

Motivated by these considerations, we take as our starting
point the self-consistent PBE potential
$v_{\mathrm{PBE}}(\mathbf{r})$ of a molecule and construct
the Kohn--Sham potential as follows,
\begin{eqnarray}
v_{\mathrm{KS}}(\mathbf{r}) &=& v_{\mathrm{PBE}}(\mathbf{r})
+ u(\mathbf{r}), \nonumber \\
u(\mathbf{r}) &=& \sum_i u_i(|\mathbf{r}-\mathbf{R}_i|)
+ \sum_{\langle ij\rangle}
u_{ij}(|\mathbf{r}-\mathbf{R}_{ij}|),
\label{eq:KS}
\end{eqnarray}
where $\mathbf{R}_i$ denotes the position of atom $i$ and
$\mathbf{R}_{ij}=(\mathbf{R}_i+\mathbf{R}_j)/2$ denotes
the midpoint of the bond connecting atoms $i$ and $j$.
The two sums run over all atoms and all chemical bonds
in the molecule, respectively. By simply placing a
potential at the midpoint of each bond, we capture the
directional nature of chemical bonding using only
spherically symmetric functions.

We now introduce the central object of this work,
a map $\mathcal{M}$ from the local geometry of a
chemical bond to its contribution to the potential
correction $u(\mathbf{r})$. Importantly, we use the \emph{same}
map for every bond in every molecule.

For each chemical bond $\langle ij\rangle$, we consider
the two ordered pairs $(i,j)$ and $(j,i)$. For the
ordered pair $(i,j)$, let $\mathcal{G}_{ij}$ specify
the atomic species at the two ends of the bond, the
bond length, and the number and angular arrangement
of neighboring bonds at each end. We map
$\mathcal{G}_{ij}$ to two radial functions,
\begin{equation}
\mathcal{M}:\; \mathcal{G}_{ij} \longmapsto
\left(w_{ij},\,m_{ij}\right),
\label{eq:map}
\end{equation}
centered at atom $i$ and the bond midpoint,
respectively. Applying the same map to
$\mathcal{G}_{ji}$ yields $w_{ji}$ and $m_{ji}$,
centered at atom $j$ and the same bond midpoint.

Summing the contributions at each center, we obtain
\begin{eqnarray}
u_i(r) &=& \sum_{j\in\mathcal{N}(i)} w_{ij}(r),
\nonumber \\
u_{ij}(r) &=& m_{ij}(r)+m_{ji}(r),
\label{eq:atom}
\end{eqnarray}
where $\mathcal{N}(i)$ denotes the set of atoms
bonded to atom $i$. By construction,
$u_{ij}=u_{ji}$.

To implement the map $\mathcal{M}$, we expand the
two radial functions in a set of Gaussians of
different widths,
\begin{eqnarray}
w_{ij}(r) &=& \sum_{\alpha} a_\alpha^{ij}
e^{-\lambda_\alpha r^2}, \nonumber \\
m_{ij}(r) &=& \sum_{\alpha} b_\alpha^{ij}
e^{-\mu_\alpha r^2},
\label{eq:bond}
\end{eqnarray}
where the Gaussian exponents $\lambda_\alpha$
and $\mu_\alpha$ are fixed throughout this work.
Learning the map $\mathcal{M}$ thus amounts to
learning how the expansion coefficients
$a_\alpha^{ij}$ and $b_\alpha^{ij}$ depend on
the local bonding geometry $\mathcal{G}_{ij}$.
We use a single fully connected feedforward neural
network for this purpose.

An important feature of our construction is that
it preserves the symmetries of the molecule.
Since the local bonding geometry $\mathcal{G}_{ij}$
is invariant under translations, rotations, and
reflections, so are the three radial functions
determined by the map $\mathcal{M}$. Moreover,
the use of the same map for all bonds ensures
that symmetry-equivalent atoms and bonds have
identical radial functions $u_i(r)$ and $u_{ij}(r)$,
respectively. Consequently, the learned potential
 $u(\mathbf{r})$ has the full point-group
symmetry of the molecule.

Once the  potential correction $u(\mathbf{r})$ is known,
we obtain the electron density of the entire molecule by
solving the Kohn--Sham equation (in atomic units),
\begin{equation}
\left[-\frac{1}{2}\nabla^2 + v_{\mathrm{PBE}}(\mathbf{r})
+ u(\mathbf{r})\right]\varphi_\ell(\mathbf{r})
= \varepsilon_\ell \varphi_\ell(\mathbf{r}).
\label{eq:KS_equation}
\end{equation}
Summing over the $N$ occupied spin orbitals, we
obtain the ground-state electron density,
\begin{equation}
n(\mathbf{r}) = \sum_{\ell=1}^{N}
|\varphi_\ell(\mathbf{r})|^2.
\label{eq:density}
\end{equation}
Since $u(\mathbf{r})$ is determined entirely by the
molecular structure and $v_{\mathrm{PBE}}(\mathbf{r})$
is held fixed at its self-consistent value, our method
requires only a single additional diagonalization of the
Kohn--Sham Hamiltonian (\ref{eq:KS_equation}) beyond a conventional PBE calculation.

\emph{Learning from electron densities.---}%
For each molecule in the training set, we know
the ground-state electron density from an accurate
many-body calculation. The corresponding Kohn--Sham
potential, however, is unknown. Our goal is to learn
the Kohn--Sham potential directly from these electron
densities.

The key idea is to construct a loss function whose
functional derivative with respect to the potential
gives the density error. To this end, following  Wu
and Yang~\cite{Wu2003}, we define the loss function
per electron for each molecule as 
\begin{equation}
\mathcal{L}[u] = \frac{1}{N}\left[
\int d^3r\, n_{\mathrm{ref}}(\mathbf{r})u(\mathbf{r})
- \sum_{\ell=1}^{N}\varepsilon_\ell
\right],
\label{eq:loss}
\end{equation}
where $n_{\mathrm{ref}}(\mathbf{r})$ is the reference
electron density obtained from an accurate many-body
calculation and $\varepsilon_\ell$ are the eigenvalues
of the Kohn--Sham Hamiltonian in
Eq.~(\ref{eq:KS_equation}). 

By the Hellmann--Feynman theorem, the functional
derivative of the sum of occupied spin-orbital energies
$\sum_{\ell=1}^{N}\varepsilon_\ell$ with respect to
$u(\mathbf{r})$ is simply the electron density. Hence,
\begin{equation}
\frac{\delta\mathcal{L}}{\delta u(\mathbf{r})}
= \frac{1}{N}\left[n_{\mathrm{ref}}(\mathbf{r})
- n(\mathbf{r})\right].
\label{eq:loss_derivative}
\end{equation}
Since the ground-state energy of the auxiliary
noninteracting system is a concave functional of
the potential, $\mathcal{L}[u]$ is convex in $u$.
Thus, any potential that reproduces the reference
electron density minimizes the loss function~\cite{Bulat2007}.

Wu and Yang originally introduced this variational
principle to determine the Kohn--Sham potential of
an individual system from its electron density
\cite{Wu2003}. Here, we use the same variational
principle to learn a single structure-to-potential map $\mathcal{M}$
[Eq.~(\ref{eq:map})] from the electron densities
of a collection of systems. To this end,
we minimize the average loss over the training set
with respect to a common set of neural network
parameters $\theta$.

Our choice of loss function also greatly simplifies
training. A single diagonalization of the Kohn--Sham
Hamiltonian yields both the occupied orbital energies
entering the loss function and the electron density
entering its functional derivative. By the chain rule, 
the gradient of the
loss function with respect to the neural network
parameters $\theta$ is given by
\begin{equation}
\frac{\partial\mathcal{L}}{\partial\theta}
= \frac{1}{N}\int d^3r\,
\left[n_{\mathrm{ref}}(\mathbf{r})-n(\mathbf{r})\right]
\frac{\partial u(\mathbf{r})}{\partial\theta}.
\label{eq:gradient}
\end{equation}
Remarkably, although the electron density depends
on the neural network parameters through the
Kohn--Sham orbitals, there is no need to differentiate
these orbitals to evaluate the gradient. Moreover,
training requires neither the reference Kohn--Sham
potentials nor the many-body ground-state energies.

We train the neural network by minimizing the average
loss over all molecules in the training set, subject to
a quadratic penalty on the deviation of the network
parameters from their initial values.

\emph{Training and validation.---}%
We now apply our method to hydrocarbons. For each of the
69 molecules considered in this work, we obtain the reference
electron density from an all-electron CCSD calculation~\cite{Purvis1982}.
We use the same orbital basis set, cc-pCVTZ for carbon~\cite{Woon1995}
and cc-pVTZ for hydrogen~\cite{Dunning1989}, throughout this work. All electronic structure calculations are performed using PySCF~\cite{Sun2020}.

To quantify the accuracy of the predicted electron density,
we define the integrated absolute density error per electron,
\begin{equation}
\eta = \frac{1}{N}\int d^3r\,
|n(\mathbf{r})-n_{\mathrm{ref}}(\mathbf{r})|.
\label{eq:error}
\end{equation}
The normalization by the total number of electrons allows
us to compare the accuracy of our predictions for molecules
of different sizes.

Since our goal is to predict the electron densities of
molecules larger than those used for training, we divide
the training and validation sets according to molecular
size. We first train the neural network on the 11 molecules
containing one to three carbon atoms and determine the
optimal regularization strength by minimizing the mean
density error on the ten molecules containing four carbon
atoms.

With the regularization strength thus determined, we train
the neural network from scratch on all 21 molecules containing
up to four carbon atoms. We repeat the training with five
independent initializations and average the resulting
potential corrections. Further computational details are
given in the Supplemental Material.

\begin{figure}[t]
\centering
\includegraphics[width=\columnwidth]{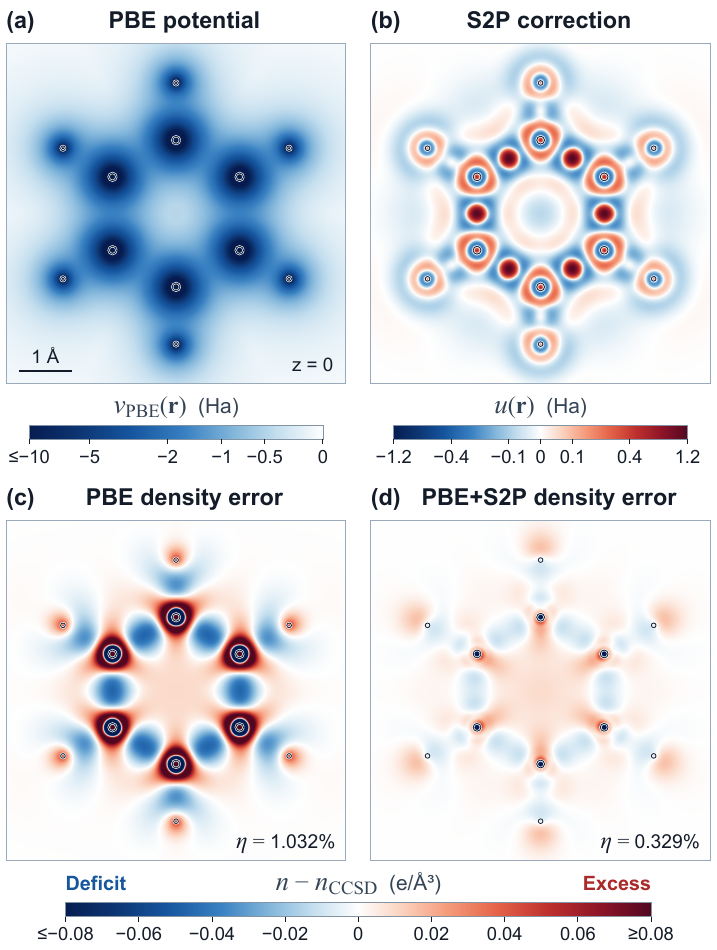}
\caption{Benzene in the molecular plane ($z=0$).
(a) Self-consistent PBE Kohn--Sham potential
$v_{\mathrm{PBE}}(\mathbf r)$ and (b) learned correction
$u(\mathbf r)$, shown on separate color scales. (c) PBE and (d) PBE$+$S2P density errors
$n(\mathbf r)-n_{\mathrm{CCSD}}(\mathbf r)$, shown on the
same linear color scale. Circles mark
the nuclei. }
\label{fig:benzene-potentials}
\end{figure}

\emph{Transfer to larger molecules.---}%
We first consider benzene. None of the molecules in the
training set contains a six-membered ring. Yet our method
reduces the density error for benzene by more than a factor
of three, from $1.032\%$ to $0.329\%$. For comparison, the
density errors obtained with SCAN and PBE0 are $0.428\%$
and $0.575\%$, respectively.

\begin{figure*}[t]
\centering
\includegraphics[width=0.9\textwidth]{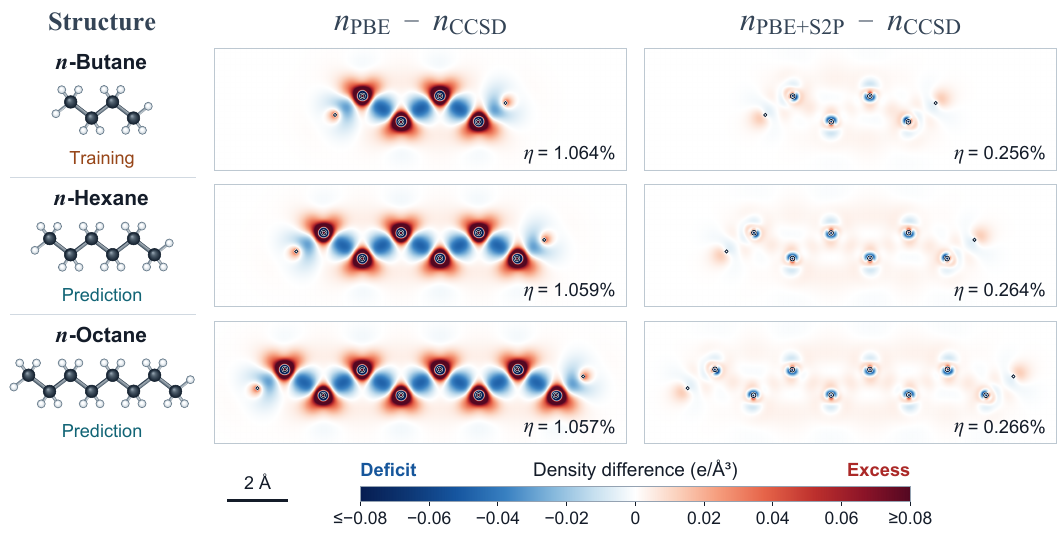}
\caption{Structures of three linear alkanes (left) and
electron density errors relative to CCSD for PBE (center)
and PBE$+$S2P (right). The maps show the plane of the
carbon backbone. Circles mark the nuclei in this plane.
Blue and red indicate a deficit and an excess of electron
density, respectively. The common linear color scale
saturates at $\pm 0.08$~electrons/\AA$^3$. The percentages
give the integrated absolute density error per electron
$\eta$ in three dimensions.}
\label{fig:alkanes}
\label{fig:alkane-density}
\end{figure*}

Figures~\ref{fig:benzene-potentials}(a) and (b) show the
self-consistent PBE potential and the learned correction
in the molecular plane of benzene. The PBE potential
has deep wells at the nuclei. The most striking features
of the learned correction are six positive peaks, one
near the midpoint of each C--C bond. No comparable
peaks appear at the midpoints of the C--H bonds.

How does the learned correction to the Kohn--Sham
potential affect the electron density? As shown in
Fig.~\ref{fig:benzene-potentials}(c), PBE places too
much electron density around the carbon nuclei and
too little in the middle of both C--C and C--H bonds.
Both errors are substantially reduced by S2P
[Fig.~\ref{fig:benzene-potentials}(d)]. In particular,
the density deficit at the midpoints of the C--C
and C--H bonds is reduced by $83\%$ and $88\%$,
respectively.

It is instructive to compare the learned potential
correction $u(\mathbf r)$ in panel (b) with the change
in electron density it induces,
$\delta n(\mathbf r)=n_{\mathrm{PBE+S2P}}(\mathbf r)
-n_{\mathrm{PBE}}(\mathbf r)$, given by the difference
between panels (d) and (c). Counterintuitively, 
the electron density \emph{increases}
near the midpoint of each C--C bond, precisely where
the potential correction exhibits a positive peak.
The electron density also increases substantially at
the midpoints of the C--H bonds, where the potential
correction is nearly zero. These observations illustrate
the nonlocal nature of the electronic response to a
change in the potential.

How well does our method transfer to larger molecules
in general? The mean density error for the 21 molecules
in the training set is 0.348\%. Upon applying the learned
potential to the 48 molecules containing five or six carbon
atoms, the mean error increases only slightly to 0.391\%.

\begin{table}[t]
\caption{Mean integrated absolute density error per electron
$\eta$, expressed in percent, relative to CCSD. The training
set consists of 21 hydrocarbons containing one to four carbon
atoms, and the test set consists of 48 hydrocarbons containing
five or six carbon atoms.}
\label{tab:density}
\begin{ruledtabular}
\begin{tabular}{lcc}
Method          & Training set & Test set \\
\hline
PBE             & 1.039 & 1.063 \\
SCAN            & 0.434 & 0.429 \\
$r^2$SCAN       & 0.572 & 0.594 \\
B3LYP           & 0.858 & 0.852 \\
PBE0            & 0.590 & 0.610 \\
M06-2X          & 0.722 & 0.737 \\
$\omega$B97M-V  & 0.663 & 0.628 \\
\hline
\textbf{PBE$+$S2P} & \textbf{0.348} & \textbf{0.391} \\
\end{tabular}
\end{ruledtabular}
\end{table}

Table~\ref{tab:density} compares the accuracy of our method
with that of seven widely used density functionals. Among
these functionals, SCAN yields the most accurate electron
densities on average for both the training and test sets.
Remarkably, PBE$+$S2P outperforms six of the seven
density functionals for \emph{every} molecule in the
test set. Even compared with SCAN, the most accurate
of the seven, PBE$+$S2P yields a smaller density
error for 33 of the 48 molecules.

To further test the transferability of our approach,
we consider the three linear alkanes shown in
Fig.~\ref{fig:alkanes}. By adding methylene groups,
we can systematically increase the size of the molecule
while keeping the local bonding geometry nearly unchanged.
Of the three molecules, only \emph{n}-butane is included
in the training set.

The middle column of Fig.~\ref{fig:alkanes} reveals a
striking regularity in the density error of PBE. As the
carbon chain grows, the same pattern of excess and
depletion of electron density repeats along the chain.
In particular, at the midpoint of every C--C bond in
the three molecules, PBE underestimates the electron
density by nearly the same amount,
$0.047$--$0.048$~electrons/\AA$^3$. As shown in the
right column, PBE$+$S2P largely removes this systematic
error in all three molecules. Averaged over the 15
C--C bond midpoints, the absolute density error decreases
by a factor of ten, from $0.0475$ to
$0.0046$~electrons/\AA$^3$.

Remarkably, as we double the number of carbon atoms
from \emph{n}-butane to \emph{n}-octane, the integrated
absolute density error per electron of PBE$+$S2P
increases only slightly (Table~\ref{tab:alkanes}). For \emph{n}-octane, 
the largest molecule considered
in this work, the density error of PBE$+$S2P is only
one quarter that of PBE and nearly one third lower
than that of SCAN.

\begin{table}[t]
\caption{Integrated absolute density error relative to CCSD
for the alkanes in Fig.~\ref{fig:alkanes}, expressed as a
percentage of the electron count.}
\label{tab:alkanes}
\begin{ruledtabular}
\setlength{\tabcolsep}{2.5pt}
\begin{tabular}{llrrr}
Molecule & Role & PBE & SCAN & PBE$+$S2P \\
\hline
\emph{n}-Butane (C$_4$H$_{10}$)
& Training   & 1.064 & 0.390 & \textbf{0.256} \\
\emph{n}-Hexane (C$_6$H$_{14}$)
& Prediction & 1.059 & 0.386 & \textbf{0.264} \\
\emph{n}-Octane (C$_8$H$_{18}$)
& Prediction & 1.057 & 0.383 & \textbf{0.266} \\
\end{tabular}
\end{ruledtabular}
\end{table}

\emph{Discussion.---}%
Our results show that the learned map from local
structure to the Kohn--Sham potential is remarkably
transferable across molecules of different sizes
and chemical character. This confirms our belief 
that the Kohn--Sham potential is
easier to learn from local structure than the very
electron density it is introduced to reproduce.

A useful analogy comes from tight-binding theory.
Consider a linear chain of six identical atoms with
one $\pi$ electron per atom and a uniform hopping
amplitude between nearest neighbors. Now close the
chain into a ring by introducing the same hopping
amplitude between the two end atoms. Although the
local Hamiltonian at the center of the chain remains
unchanged, the $\pi$ bond order there changes, and
with it the electron density in the vicinity of
the central bond.

This simple example suggests why the Hamiltonian
is more transferable than the electron density.
In S2P, we learn a local rule for constructing
the Kohn--Sham Hamiltonian from individual bonds.
The same rule applies whether these bonds form
a chain or a ring. How the electrons redistribute
in each case follows from solving the Kohn--Sham
equation for the entire molecule. 
S2P learns a local rule and solves a global problem.

Looking ahead, we envision constructing the
Kohn--Sham potential directly from the positions
and charges of the nuclei, dispensing with
self-consistency altogether. A single diagonalization
would then take us from chemical structure to electronic
structure. 

\begin{acknowledgments}
\emph{Acknowledgments.---} ChatGPT-6.3 Astra  helped me design the neural network, perform the numerical calculations, and
prepare this manuscript. This work was supported
by a Simons Investigator Award from the Simons
Foundation.
\end{acknowledgments}

\end{document}